\documentclass[11pt]{article}

\usepackage[margin=1in]{geometry}
\usepackage[T1]{fontenc}
\usepackage{lmodern}
\usepackage{microtype}
\usepackage{amsmath,amssymb}
\usepackage{booktabs}
\usepackage{tabularx}
\usepackage{enumitem}
\usepackage{xcolor}
\usepackage[hidelinks]{hyperref}
\usepackage{url}

\newcommand{\repo}{\url{https://github.com/henryzhangpku/autonomous-quant-researcher}}

\newcommand{\paperauthor}{Henry Zhang\\\paperaffiliation\\\texttt{github.com/henryzhangpku}}
\newcommand{\aboutauthor}{%
\paragraph{About the author.} Henry Zhang is a quantitative engineer with
fifteen years building research platforms and production trading systems,
including eight years at BlackRock and two at PIMCO. The research engine used here
is open source at
\url{https://github.com/henryzhangpku/autonomous-quant-researcher}; more
research and notes at \url{https://henryzhang.substack.com} and
\url{https://www.officialhenryzhang.com}.}

\title{Options Flow in Spot Crypto ETFs Does Not Predict the Weekend:\\
A Pre-Specified Null, a Contrarian Lead, and a Frozen Forward Test}
\author{\paperauthor}
\date{November 2026}

\begin{document}
\maketitle

\begin{abstract}
Spot bitcoin and ether ETFs trade options during US market hours, while the
coins they hold trade all weekend. Does Friday's options flow in these ETFs
predict the weekend crypto move? We test this with the printed flow that
retail traders see: notable prints recorded by a commercial flow provider on
IBIT, ETHA, FBTC, GBTC, ARKB and BITO, labelled bullish or bearish by the
usual aggressor and type rules. A pre-specified grid of 12 Friday signals
(including two naive baselines) against seven weekend targets, on 60
weekends from July 2025 to September 2026, finds nothing: the lowest
$p$-value among 84 cells is 0.011 against a Bonferroni bar of 0.0006, the
direction call implied by the flow is right 50\% of the time at 48 hours, and
the lowest raw $p$-values belong to the baselines. Sixty weekends can only
detect a rank correlation above about 0.43 at that bar, so the null rules out
a large effect, not a moderate one. A second grid, written after the first
was read, pools flow over 1 to 20 days and looks up to two weeks ahead. The
sign is contrarian almost everywhere, but most of the apparent strength is a
regime: the 20-day call share trends strongly over the sample (Spearman
$-0.84$ with time), and its predictive correlation shrinks from $-0.26$ to
about $-0.11$ once both series are detrended. One cell stands out: 20-day
basket bull share against the two-week ETH return (Spearman $-0.42$, $-0.41$
detrended, present in both halves). It does not clear the grid's bar
(Bonferroni-adjusted $p\approx 0.3$), though it is robust to the overlap in
two-week returns (Hansen--Hodrick $t=-3.3$; $-0.46$ and $-0.37$ on the two
non-overlapping halves). It was found in-sample, on one asset, with no
mechanism we can identify, so we treat it as hypothesis generation. We froze
it as a rule with fixed acceptance criteria, to be judged once on Fridays
from 9 October 2026 after 25 resolved non-overlapping calls. At the
in-sample call rate that takes about two years. By simulation the criteria
pass a null signal in under 2\% of paths and a signal half the in-sample size
in about a third.
\end{abstract}

\section{Introduction}

Option trading can lead the underlying when informed traders prefer the
leverage of options~\cite{easley1998option}. Signed option volume predicts
stock returns~\cite{pan2006information}, as do the option-to-stock volume
ratio~\cite{johnson2012option}, deviations from put--call
parity~\cite{cremers2010deviations} and the shape of the implied volatility
smirk~\cite{xing2010smirk}. A second literature finds the opposite in the
flow that is most visible: option activity by retail and small traders is
largely speculative, concentrated in calls, and not informed about future
returns~\cite{lakonishok2007option,bryzgalova2023retail}.

Spot crypto ETFs offer an unusually clean setting for this question. Their
options trade from Monday to Friday, while bitcoin and ether trade all weekend.
If Friday's options tape contains information, the weekend is a 64-hour
window in which it must show up in a price that keeps trading while the ETF
and its options are shut. Crypto returns have their own factor and momentum
structure~\cite{liu2021risks,liu2022common} and persistent cross-venue price
differences~\cite{makarov2020trading}, but we know of no test of whether ETF
options flow forecasts the weekend.

We test the version of the question that matters to a trader watching a flow
feed: notable prints as a commercial provider records and labels them. We
make three contributions.
\begin{enumerate}[leftmargin=*,itemsep=2pt]
\item A pre-specified \textbf{null} for the weekend horizon, across 84 cells,
with the baselines reported alongside the flow signals and the detectable
effect size stated.
\item A \textbf{horizons grid} that shows how a strong-looking
contrarian correlation is mostly a regime shift, together with the checks
(detrending, split halves, non-overlapping subsamples) that reveal it.
\item One \textbf{lead} that fails the grid's bar but holds up under overlap
corrections, labelled as in-sample and frozen as a rule with acceptance
criteria, together with the size and power of that forward test.
\end{enumerate}

\section{Data}

\paragraph{Flow.} Options prints come from a commercial flow provider that
stores ``notable'' prints (large or aggressive trades), not the full
consolidated tape. Each print has its premium, side and type. A print is labelled
bullish (calls bought at the ask, puts sold at the bid) or bearish (the mirror
cases) by the provider's direction rules, as reproduced in the research service
that feeds the engine. Coverage begins in July 2025 for these names; earlier
stored history is empty. The sample is thin early on: the median Friday has 12
IBIT prints (minimum 1, maximum 261). Before June 2026 the median trading day
has 9 IBIT prints; from June 2026 it has 45 (interquartile range 31 to 98).
ARKB has 4 prints in the whole stored window, GBTC 25 and FBTC 49, so the
basket is IBIT and ETHA in practice: IBIT carries 85\% of the basket's premium
in the median 20-day window and ETHA 12\%. A median of 14\% of premium (at most
29\%) has no direction label and counts only in the denominator. The history
was downloaded in October 2026 from the provider's stored records. It is not
point-in-time: which prints the provider kept as notable, and how it labelled
them, are as of the download.

\paragraph{Prices.} BTC/USD and ETH/USD hourly bars, and IBIT and ETHA daily
and hourly bars, from Alpaca, starting June 2025.

\paragraph{Events and targets.} The weekend study uses Fridays from 11
July 2025 to 25 September 2026. Of 64 Fridays, three were market holidays and
one (28 November 2025, a half day) has no stored IBIT prints, which leaves 60
weekends. Targets are BTC and ETH log
returns from Friday 16:00~ET to +24 hours, +48 hours and Monday 09:00~ET, and
IBIT's gap from Friday close to Monday open. The horizons study adds daily events
(313 trading days, 308 with a next-day return) and targets out to ten trading
days, and for Friday events out to two weeks. ``Two weeks'' in the study is
ten trading days ahead. When a market holiday falls in the window that is the
Monday after, not the Friday: 15 of the 58 Fridays with a two-week outcome.

\section{Design}

Both studies are scripts whose docstrings fix events, signals, targets, tests
and the significance bar. The docstrings were written before the scripts were
run, but each script was committed to version control together with its
results, so no timestamp separates design from result. We therefore call the
grids pre-specified, not pre-registered. The horizons grid was written after
the weekend grid had been read, on the same Fridays, and the weekend study's
own tercile table already pointed contrarian; it is not blind to the data.
Both were run against the research data lake that feeds Autonomous Quant
Researcher~\cite{zhang2026engine}.

\paragraph{Weekend grid.} There are 12 Friday signals. Ten are flow features:
IBIT premium-weighted bull share, its net-directional share (which turned out
to be numerically identical to bull share, so the grid has 11 distinct
signals), the direction call the flow implies, the provider's own day-level call
share and sentiment label, the sign of the day's largest print, a pure-ETF
basket bull share, a basket with MSTR and COIN at half weight, the pooled
week's bull share, and ETHA's own bull share. Two are naive baselines: the
signs of BTC's and of IBIT's Friday returns. Each is tested against seven
targets by Spearman correlation, sign hit rate (binomial test) and a Welch
$t$-test on signed means. The docstring set the bar at $p<0.001$, from a
planned count of about 54 cells. The grid that ran has 84 cells (77 distinct),
so the Bonferroni bar is $0.05/84=0.0006$; we report against both. With 60
weekends a Spearman correlation must exceed 0.43 in absolute value to clear
it. Power against a true correlation of 0.3 is about 17\% at $p<0.001$ and
65\% at $p<0.05$, and the 95\% interval around a zero estimate is about
$\pm 0.25$.

\paragraph{Horizons grid.} Flow is pooled over trailing windows of 1, 3, 5, 10
and 20 trading days (IBIT and basket bull share, IBIT call share and premium),
on daily and Friday events. The Bonferroni bar was set for 400 tests
($p<0.000125$). The stored result tables hold 320 cells, and 80 of the daily
cells are scored a second time on a non-overlapping subsample, which is the
only robustness check the docstring names. Split halves, the correlation of
signal and target with time, and linear detrending of both were added after
the grid was read, and were run on 18 of the strongest cells. They are
diagnostics chosen with the results in view, not pre-specified tests.

\section{Results}

\subsection{The weekend: nothing}

\begin{table}[t]
\centering
\small
\begin{tabular}{@{}llrrrr@{}}
\toprule
Signal & Target & $n$ & Spearman & $p$ & Hit rate \\
\midrule
IBIT Friday return sign (baseline) & ETH +48h & 59 & $-0.33$ & 0.011 & 0.36 \\
IBIT Friday return sign (baseline) & ETH Monday & 59 & $-0.30$ & 0.023 & 0.34 \\
BTC Friday return sign (baseline) & ETH +48h & 59 & $-0.27$ & 0.039 & 0.39 \\
Largest print sign & ETH +24h & 51 & $+0.26$ & 0.063 & 0.61 \\
IBIT bull share & ETH Monday & 60 & $-0.24$ & 0.067 & 0.44 \\
\midrule
Flow direction call & BTC +24h & 40 & $+0.16$ & 0.34 & 0.60 \\
Flow direction call & BTC +48h & 40 & $+0.05$ & 0.78 & 0.50 \\
Flow direction call & BTC Monday & 40 & $-0.11$ & 0.51 & 0.45 \\
\bottomrule
\end{tabular}
\caption{The five lowest raw $p$-values in the 84-cell weekend grid (top),
and the direction call implied by the flow (bottom). The Bonferroni bar is
$p<0.0006$ ($p<0.001$ as first written); no cell is near either.}
\label{tab:weekend}
\end{table}

No cell clears the bar (Table~\ref{tab:weekend}). Three of 84 cells have a
Spearman $p$ below 0.05, where about four would be expected by chance. The three lowest raw $p$-values
are baselines, not flow: a weekend reversal of Friday's ETF move in ETH. The
direction call implied by Friday's flow is right 60\% of the time over 24
hours, exactly 50\% over 48 hours and 45\% by Monday morning. The provider's
own day-level call share and sentiment label are flat, with hit rates of
45--53\% and 41--56\%. The
largest print of the day is the only flow feature with a positive 24-hour reading
(61--63\% hit rates, Welch $p$ of 0.02--0.03). It is gone at 48 hours and by
Monday, the pattern of noise across many cells rather than of an edge.

If anything, the continuous IBIT bull share points the wrong way. In the
most bullish third of Fridays, BTC averaged $-52$~bps by Monday morning
(45\% up), against $+116$~bps (65\% up) in the middle third. A Welch test
of those two thirds gives $p=0.03$, but the cut was chosen after the fact and
is one of many, so we give it no weight. The unconditional weekend drift over the window was small and positive: BTC's
48-hour median was $+42$~bps, up on 63\% of weekends. That is the bar a
directional rule had to beat, and none did.

\subsection{Longer horizons: contrarian, and mostly a regime}

Pooling flow over longer windows changes the sign pattern but not the
conclusion. On daily events the correlation between recent flow and the
forward return is negative in almost every cell. The strongest raw cell, IBIT
20-day call share against the 10-day BTC return, has Spearman $-0.26$
($p<0.0001$, $n=297$ overlapping observations; 299 in the robustness
script, which keeps two days the grid drops).

Three checks dismantle it (Table~\ref{tab:robust}). The 20-day call share
trends hard over the sample (Spearman $-0.84$ with time): IBIT flow went from
call-heavy in 2025 to put-heavier in 2026 while crypto drifted up. Detrending
both series cuts the correlation to $-0.11$ ($p=0.06$ overlapping; $p=0.52$
on the 30 non-overlapping periods). And the effect lives entirely in the
second half of the sample: in the six call-share cells with multi-day targets
that we checked, the first-half correlation is positive ($+0.05$ to $+0.14$)
and the second-half correlation negative ($-0.27$ to $-0.38$). Across all 90
directional daily cells the first-half sign is positive in 56.

The best daily lead after detrending, three-day call share against the next
five trading days ($-0.15$ detrended; $-0.20$, $p=0.13$, on 61
non-overlapping weeks), turns out to be about put-dominant episodes. IBIT
flow is call-heavy on 80\% of days. On the 64 days when puts dominated the
last three sessions, BTC averaged $+223$~bps over the next five days (median
$+120$, up 67\%). Forty-two of those days fall in January, June, July and August 2026, and
the 64 days form about 15 separate runs, so they are far fewer than 64
independent observations.

\begin{table}[t]
\centering
\small
\begin{tabular}{@{}llrrrrr@{}}
\toprule
Signal & Target & $n$ & 1st half & 2nd half & Signal $\sim$ time & Detrended \\
\midrule
\multicolumn{7}{@{}l}{\emph{Daily events}}\\
IBIT call share, 20d & BTC 10d & 299 & $+0.11$ & $-0.35$ & $-0.84$ & $-0.11$ \\
IBIT call share, 20d & BTC 10d (non-overl.) & 30 & $+0.20$ & $-0.33$ & $-0.85$ & $-0.12$ \\
IBIT call share, 3d & BTC 5d & 304 & $+0.05$ & $-0.35$ & $-0.50$ & $-0.15$ \\
IBIT call share, 3d & BTC 5d (non-overl.) & 61 & $+0.06$ & $-0.43$ & $-0.53$ & $-0.20$ \\
\multicolumn{7}{@{}l}{\emph{Friday events}}\\
\textbf{Basket bull share, 20d} & \textbf{ETH 14d} & 58 & $\mathbf{-0.34}$ & $\mathbf{-0.49}$ & $-0.14$ & $\mathbf{-0.41}$ \\
Basket bull share, 20d & BTC 14d & 58 & $+0.00$ & $-0.37$ & $-0.14$ & $-0.13$ \\
Basket bull share, 10d & BTC Monday & 60 & $-0.11$ & $-0.44$ & $-0.24$ & $-0.31$ \\
IBIT premium (log), 20d & $|$ETH 7d$|$ & 59 & $-0.33$ & $-0.22$ & $+0.56$ & $-0.19$ \\
\bottomrule
\end{tabular}
\caption{Robustness of the horizons grid: Spearman correlations by sample
half, the signal's correlation with time, and the correlation after linear
detrending of both series. ``Non-overl.'' uses one observation per target
horizon; $|\cdot|$ is the absolute move. Only the bold cell has the same sign
in both halves, little trend and a detrended correlation near its raw value.
The cells were chosen after the grid was read.}
\label{tab:robust}
\end{table}

\subsection{One lead passes the diagnostics but not the bar}

On Friday events, the 20-day pure-ETF basket bull share against ETH's return over
the next two weeks has Spearman $-0.42$ ($p=0.0009$, $n=58$). It is present
in both halves ($-0.34$ and $-0.49$), its signal barely trends ($-0.14$), and
detrending leaves it at $-0.41$ ($p=0.001$). Net-bullish 20-day basket flow was
followed by a mean ETH move of $-485$~bps over two weeks, and net-bearish flow
by $+325$~bps (Welch $p=0.017$). The medians are $-59$ and $+172$~bps, so the
means are driven by the tails. ETH's unconditional two-week mean over the
sample is $-94$~bps (median $+61$).

\paragraph{Multiple testing.} The cell does not clear the grid's bar: its
$p$-value is six to seven times too large. Bonferroni-adjusted, $p=0.30$ for
the 320 stored cells and 0.37 for the 400 planned. A grid of this size
produces a cell this strong by chance about one time in three or four. The
diagnostics above were applied to hand-picked cells and do not lower that bar.

\begin{table}[t]
\centering
\small
\begin{tabular}{@{}lr@{}}
\toprule
Check on basket bull share (20d) vs.\ ETH two weeks, $n=58$ & Result \\
\midrule
Spearman, naive & $-0.42$ ($p=0.0009$) \\
OLS slope, $t$ & $-4.05$ \\
Hansen--Hodrick, one lag, $t$ & $-3.31$ ($p=0.0016$) \\
Newey--West, one / two / four lags, $t$ & $-3.62$ / $-3.58$ / $-3.65$ \\
Every second Friday, first set ($n=29$) & $-0.46$ ($p=0.012$) \\
Every second Friday, second set ($n=29$) & $-0.37$ ($p=0.047$) \\
Stationary-bootstrap null, mean block 4 / 8 weeks & $p=0.004$ / $0.009$ \\
Bootstrap 95\% interval, mean block 8 weeks & $-0.62$ to $-0.09$ \\
Effective sample, Bartlett formula on ranks & 31 \\
Effective sample implied by the bootstrap null & 37 to 51 \\
Thirds of the sample & $-0.50$, $-0.12$, $-0.52$ \\
Outcome to the Friday 14 calendar days later & $-0.40$ ($p=0.002$) \\
Fridays from August 2025 (full 20-day windows) & $-0.38$ ($p=0.004$) \\
Controlling for ETH's trailing 20-day return & $-0.37$ ($p=0.005$) \\
Same basket vs.\ BTC two weeks & $-0.16$ ($p=0.23$) \\
Bonferroni-adjusted $p$, 320 / 400 cells & 0.30 / 0.37 \\
\bottomrule
\end{tabular}
\caption{Inference for the lead under overlap, and the checks added in
review. Two-week outcomes on weekly events overlap by one week, so the
Hansen--Hodrick and Newey--West errors use at least one lag. The
bootstrap resamples signal and outcome in blocks, independently for the null
and jointly for the interval. All of these were computed after the lead was
selected.}
\label{tab:overlap}
\end{table}

\paragraph{Overlap.} Two-week targets on weekly events overlap by half, and
the signal is persistent: its autocorrelation is 0.75 at one week and 0.53 at
two, against 0.52 and 0.19 for the outcome. Table~\ref{tab:overlap} shows that
this costs less than halving the sample. The effective sample is between
about 31 and 51, the Hansen--Hodrick and Newey--West $t$-statistics are $-3.3$
to $-3.7$, and each of the two non-overlapping halves is nominally
significant on its own. None of these is close to the grid's bar. The middle
third of the sample, December 2025 to April 2026, shows nothing.

\paragraph{Identification.} We cannot say why this cell and not its
neighbours. The basket is mostly a bitcoin signal, yet it does not predict BTC
($-0.16$; $-0.13$ detrended) and does predict ETH and ETH's return relative to
BTC ($-0.50$). IBIT's own 20-day bull share against the same ETH target is
$-0.27$, and the 10-day basket $-0.30$: the lead is the strongest corner of
the grid. The signal is also related to ETH's own past: its correlation with
ETH's trailing 20-day return is $-0.38$, and that trailing return predicts the
next two weeks ($+0.32$), so part of the lead is ETH momentum in this sample.
Controlling for the trailing return leaves $-0.37$. A contrarian reading of
retail-visible flow, in which ether's next fortnight is weak after the tape has
leaned bullish for a month, fits the speculative, call-heavy character of
retail option demand~\cite{lakonishok2007option,bryzgalova2023retail}, but
that story would predict bitcoin first. Fourteen months of one asset from one
provider identify neither a cause nor a stable relation.

\paragraph{Fragility, costs and capacity.} The median 20-day window holds 392
prints and \$88 million of premium (minimum 45 prints and \$16 million). The
largest single print is 4.7\% of the window's premium in the median window and
18.5\% at most, and removing it would change the frozen rule's call on 12 of 62
Fridays. The first three Fridays use windows of 8, 13 and 17 days because
stored history starts on 1 July 2025. Applied in-sample, the frozen rule makes
24 calls in 7 runs (7 down, 17 up) with a hit rate of 79\%; on the 15 calls
that do not overlap the mean signed outcome is $+692$~bps with a standard error
of 255. A round trip in ETH costs well under 50~bps, so trading costs do not
decide whether this is real; sampling error and selection do. Funding or borrow
on the short side is not modelled. Capacity in ETH is not the constraint; the
thinness of the signal is. No trading strategy is claimed.

\section{A frozen forward test}

Because the lead was found in-sample, the only honest test is on data that
did not yet exist. On 4 October 2026, before any forward Friday, we froze this
rule. Every Friday at 16:00~ET, $s$ is the premium-weighted bull share
of the last 20 trading days of prints, pooled over the six ETFs. If
$s>+0.10$, call ETH down over the next two weeks; if $s<-0.10$, call it up;
otherwise make no call. The 0.10 band does not move.

The rule will be judged once, when 25 non-overlapping calls have resolved.
All three criteria must hold: a hit rate of at least 60\% on called weeks;
Spearman$(s,\text{outcome})\le -0.25$ with $p<0.05$ on all forward Fridays; and
a negative mean outcome after DOWN calls and a positive one after UP calls.
Failing any of them retires the lead, and there is no tuning step in between.
Forward Fridays begin on 9 October 2026. Flow collection then lapsed: the
provider serves only a rolling few days, and every trading day from 12 to 28
October 2026 is unrecoverable. On 2 November, before any call it affects could
resolve, we fixed how the gap is handled. A Friday whose 20-day window contains
a missing or partial day gets no call and does not count toward the 25. That
loses the Fridays of 16 and 23 October and excludes those from 30 October to
20 November; scoring resumes on 27 November. The rule, the criteria and the gap
note are registered at \url{https://osf.io/kbfma}.

\paragraph{Status.} No call has been made. One forward Friday is on the
ledger: on 9 October $s=-0.008$, inside the band, and ETH's outcome was
$-3.4\%$. It counts toward the second criterion only. The scorer also wrote a
row for 16 October from a window with missing days ($s=+0.007$, no call); the
gap rule excludes it. An earlier draft and the registration text said no
forward outcome had been scored. These two no-call rows had been, on
7 November.

\paragraph{What the test can and cannot show.} We simulated the rule by
resampling the in-sample signal in blocks and drawing weekly ETH returns, with
a dependence set to give a chosen true correlation. With no dependence the
three criteria pass together in 1.4\% of paths (1.9\% with ETH's drift
removed). The hit-rate criterion alone would pass a coin flip 21\% of the
time; the correlation criterion does the work. With a true correlation of
$-0.42$ the rule passes in 89\% of paths, with $-0.30$ in 60\%, and with
$-0.21$, half the in-sample value, in 33\%. An in-sample estimate picked from
a grid is biased upward, so a real but smaller effect is more likely to be
retired than confirmed. The test is strict on false positives and has modest
power.

\paragraph{Limitations of the frozen rule.} These could only be repaired by
changing the rule, so they are stated and left alone.
\begin{enumerate}[leftmargin=*,itemsep=1pt]
\item \emph{The band is wider than described.} The registration says about the
middle third of in-sample Fridays lies inside $\pm 0.10$. In fact 59\% do, so
the rule calls on about four Fridays in ten.
\item \emph{The verdict takes about two years, not one.} In-sample the rule
made 15 non-overlapping calls in 58 Fridays. In simulation the 25th resolves
after a median of 102 Fridays (80\% of paths between 84 and 124), before
counting the gap.
\item \emph{The outcome horizon has two readings.} The registered text says the
Friday two weeks later; the scorer, like the study, takes ten trading days,
which is a Monday in holiday weeks. We will report both.
\item \emph{Counting is not fully defined.} The registration does not say which
calls count toward the 25 when consecutive Fridays both call, or whether the
60\% is taken over those 25 or over all called Fridays. It does not say what
happens to the third criterion if one side is never called. We will report
every reading and treat a disagreement between them as a failure.
\item \emph{The second criterion uses a naive $p$-value} on overlapping
Fridays. The simulation above includes that overlap.
\item \emph{Timing of the record.} The rule was committed privately on
4 October. The acceptance criteria are in a note dated the same day; the
earliest commit of that note we can point to is 10 October, a day after the
first forward Friday and 13 days before any forward outcome resolved. The gap
rule was added on 2 November, when ETH's path since 9 October was public; it
only removes Fridays. Public registration is 13 November, five weeks into the
forward window.
\end{enumerate}

\section{Limitations}

The weekend null is bounded by its power: 60 weekends cannot exclude a rank
correlation of 0.2 or 0.3. The provider records notable prints, not the full
options tape, so these results concern the flow a trader sees on a feed, not signed volume in the
sense of~\cite{pan2006information}. Before mid-2026 the sample of prints is thin,
and several ETFs contribute almost nothing. Sixty weekends of fat-tailed
returns let a handful of weekends dominate any mean, which is why medians and
hit rates are reported. The sample spans 15 months and a single change of
regime in the flow itself. Only Friday's prints were used in the weekend study,
as pre-specified. Timing within the day, strike and expiry structure, and
conditioning on the week's trend were not tested. The flow history is not point-in-time, and we did not check
whether any stored print is stamped after 16:00~ET. The two grids share their
data and were not blind to each other. The lead is one cell of a grid, fails
that grid's bar and is in-sample; the forward test, not this paper, decides
it, and that test has the limitations listed above. No trading costs are
applied, because no trading strategy is claimed.

\section{Conclusion}

On 60 weekends, Friday's options flow in spot crypto ETFs, as a retail flow
feed shows it, shows no relation to the weekend move in bitcoin or ether that
a sample of this size could detect. Over one to two weeks
the flow reads as contrarian, but most of that is a shift in the flow's own
composition over 2025--2026, which detrending and split samples expose. One
cell holds up under those diagnostics and under corrections for overlapping
returns, but it fails the grid's multiple-testing bar, has no identified
mechanism, and rests on a thin signal. It is reported as what it is, an
in-sample lead with an effective sample of 30 to 50 observations, and it is
frozen as a rule whose verdict about two more years of data will write.

\paragraph{Reproducibility.} Engine code and a reference mission are
at\\ \repo.\\
That repository does not hold this study's scripts. The flow data are licensed
and are not redistributed. Campaign records and both study scripts are
available from the author on request; the frozen forward rule is public at
\url{https://osf.io/kbfma}. For this revision the event tables were rebuilt
from the raw files with the study's code and every reported statistic was
recomputed; the review notes are kept with the paper source.

\aboutauthor

\paragraph{Disclaimer.} All results are hypothetical research evidence and
not investment advice.

\end{document}